\documentclass[letterpaper,journal,final]{IEEEtran}

\newcommand{\subparagraph}{}

\usepackage{graphicx,psfrag}
\usepackage{amsmath,amssymb,amsfonts,mathrsfs,mathtools}
\usepackage{color,epstopdf}
\usepackage{algorithmic}
\usepackage{enumerate} 
\usepackage{subfigure}
\usepackage{floatrow}
\usepackage{float}
\usepackage{stfloats}
\usepackage{flushend}
\usepackage{bbold}
\usepackage{dsfont}
\usepackage{mathrsfs}
\usepackage{relsize}
\usepackage{relsize}
\usepackage{comment}

\usepackage{amssymb}
\usepackage{algorithm}
\usepackage{algorithmic}

\newtheorem{rem}{Remark}
\newtheorem{assumption}{Assumption}

\newtheorem{theorem}{Theorem}

\newcommand{\bbm}{\begin{bmatrix}}
\newcommand{\ebm}{\end{bmatrix}}

\def\qedp{\hspace*{\fill}~{\tiny $\blacksquare$}}
\def\be{\begin{equation}}
\def\ee{\end{equation}}
\def\ba{\begin{array}}
\def\ea{\end{array}}
\def\eqa{\begin{eqnarray}}
\def\eqe{\end{eqnarray}}

\definecolor{darkgreen}{rgb}{0.0, 0.55, 0.0}
\definecolor{amaranth}{rgb}{0.9, 0.17, 0.31}
\usepackage[prependcaption,colorinlistoftodos]{todonotes}

\def\qedp{\hspace*{\fill}~{\tiny $\blacksquare$}}

\begin{document}

\title{Neural Controller Synthesis From Data With Measurement Errors
		
	}	
	
	\author{Zhongjie Hu, Zhi-Wei Liu
		\thanks{Zhongjie Hu and Zhi-Wei Liu are with
			the Key Laboratory of Image Processing
			and Intelligent Control and School of Artificial Intelligence and Automation, Huazhong University of Science and Technology, Wuhan 430074, China.}%
	}

	\maketitle

	\begin{abstract}
		We consider the problem of synthesizing neural feedback controllers for unknown nonlinear systems subject to measurement errors in the states, inputs, and state derivatives. Based on
		an ellipsoidal over-approximation of the set of data-consistent models, robust Lyapunov conditions are derived and embedded into a counterexample-guided training loop to jointly synthesize a neural controller and a neural Lyapunov function. Formal stability certification is achieved through the
		integration of SMT verification with local Lyapunov analysis,
		which rigorously establishes robust asymptotic stability.
	\end{abstract}

	
	\section{Introduction}
	
	\IEEEPARstart{L}{EARNING}-based control has emerged as a powerful framework for governing complex dynamical systems whose explicit physical models are unavailable. Within this paradigm, a foundational step is the identification of the underlying dynamics from experimental data. In practical applications, however, the collected data are inevitably subject to measurement errors, caused by sensor and actuator inaccuracies across the measured states, inputs, and state derivatives. Consequently, the true system remains indistinguishable from the set of possible models compatible with the noisy measurements. This fact naturally motivates the synthesis of a robust controller to guarantee stability across all \textit{data-consistent} models, in line with recent works on data-driven control \cite{de2019formulas, BisoffiAUT2021Petersen, BisoffiSCL2021tradeoffs}.
	
	To date, data-driven methods under measurement errors focus primarily on linear or polynomial dynamics, wherein controllers and Lyapunov functions are synthesized via semidefinite programming (SDP) and sum-of-squares (SOS) techniques \cite{bisoffi2024controller, miller2024robust, li2026controller, chen2025data}. Despite their computational tractability, the restriction of controllers and Lyapunov functions to predetermined structures inevitably introduces conservatism, particularly for dynamics with non-polynomial terms. To circumvent these structural limitations, neural networks, by virtue of their universal approximation property, offer an expressive alternative to parameterize both feedback controllers and Lyapunov functions \cite{chang2019neural, zhou2022neural, wang2026designing}.
	
	However, the deployment of neural networks within data-driven control introduces theoretical and computational challenges. On the one hand, network parameter updates rely on discrete state samples, whereas stability certificates must hold continuously over the entire domain of interest. On the other hand, the non-convex nature of neural architectures precludes the direct use of standard convex tools, such as SDP and SOS. To handle such non-convex conditions, Satisfiability Modulo Theories (SMT) provides an effective avenue for formal stability verification \cite{barrett2018satisfiability, edwards2025general}. While SMT was deployed in \cite{hu2026learning} to verify neural controllers subject to state-derivative measurement errors, to the best of our knowledge, formal stability certification under joint state, input, and state-derivative measurement errors remains unaddressed.
	
	\textit{Contribution.} To bridge this gap, this paper develops a neural controller synthesis and verification framework for unknown nonlinear systems subject to such joint measurement errors. First, sample-wise consistency constraints are formulated to construct an ellipsoidal over-approximation of all data-consistent dynamics. Next, based on this set-membership characterization, robust Lyapunov conditions are formulated and translated into a loss function to jointly update the neural controller and neural Lyapunov function toward certifiable candidates via counterexample-guided optimization.
	Finally, to avoid numerical issues near the equilibrium, we combine SMT verification over an outer region with local Lyapunov analysis over an inner exclusion ball, which together guarantee robust asymptotic stability.
	
	\textit{Outline.} The remainder of this paper is organized as follows. Section~\ref{sec:problem} presents the system setup and problem formulation. Section~\ref{sec:controller_synthesis_noise} characterizes the set of data-consistent dynamics under measurement errors and derives the robust Lyapunov stability conditions. Section~\ref{sec:synthesis_verification} details the neural synthesis architecture and the counterexample-guided verification pipeline. Section~\ref{sec:numerical_results} validates the proposed framework via a numerical example, and Section~\ref{sec:conclusion} concludes the paper.

	\textit{Notation.} Throughout this paper, $\mathbb{S}_{>0}^n$ denotes the set of $n \times n$ real symmetric positive definite matrices, and $I_n$ denotes the $n \times n$ identity matrix. For a real symmetric matrix $M$, $M \succ 0$ ($M \succeq 0$) indicates positive definiteness (semidefiniteness), $M \prec 0$ ($M \preceq 0$) indicates negative definiteness (semidefiniteness), and $\lambda_{\min}(M)$ and $\lambda_{\max}(M)$ represent its smallest and largest eigenvalues, respectively. In symmetric block matrices, the asterisk $*$ stands for blocks inferred by symmetry. For a vector $v$ and a matrix $M$, $\Vert{}v\Vert{}_2$ denotes the Euclidean norm and $\Vert{}M\Vert{}_2$ the spectral norm.   For a twice continuously differentiable scalar function $h$, $\nabla^2 h(x)$ denotes its Hessian matrix evaluated at $x$. Given sets $\mathcal{A}, \mathcal{B} \subset \mathbb{R}^n$, $\mathcal{A} \setminus \mathcal{B}$ denotes the set difference and $\partial \mathcal{A}$ the boundary of $\mathcal{A}$. The symbol $\vee$ denotes the logical OR operator. Finally, the activation functions $\operatorname{tanh}(\cdot)$ and $\operatorname{ReLU}(\cdot)$ are defined for $y \in \mathbb{R}$ as $\operatorname{tanh}(y) := \frac{e^y - e^{-y}}{e^y + e^{-y}}$ and $\operatorname{ReLU}(y) := \max(0, y)$, and are applied element-wise to vectors.

	\section{System Set-up and Problem Formulation}\label{sec:problem}
	
	Consider a continuous-time nonlinear system described by
	\begin{equation}
		\label{sys.d}
		\dot x = f(x,u),
	\end{equation}
	where $x \in \mathbb{R}^n$ and $u \in \mathbb{R}^m$ denote the state and the control input, respectively, and $f: \mathbb{R}^n \times \mathbb{R}^m \to \mathbb{R}^n$ is an unknown  vector field. Without loss of generality, we assume that the origin is an equilibrium of the system, i.e., $f(0, 0) = 0$. 
	
	To facilitate control synthesis, we characterize our prior knowledge of the dynamics through the following standing assumption.
	\begin{assumption} \label{ass:f}
		We know a dictionary of continuously differentiable basis functions $Z \colon \mathbb{R}^n \times \mathbb{R}^m \to \mathbb{R}^s$ satisfying $Z(0,0) = 0$, such that 
		$f(x,u) = A Z(x,u)$ for some unknown matrix $A \in \mathbb{R}^{n \times s}$. \hfill $\square$
	\end{assumption}  
	
	Under Assumption \ref{ass:f}, the system dynamics in \eqref{sys.d} can be rewritten as
	\begin{equation}
		\label{sys.d2}
		\dot x = A Z(x,u).
	\end{equation}
	Representing nonlinear dynamics via a linear combination of predefined basis functions is a classical paradigm in data-driven modeling and nonlinear system identification \cite{brunton2016discovering}. 
	
	\noindent \emph{Problem.}~The control objective is to synthesize a state feedback controller
	\begin{equation}
		\label{eq:control}
		u = \phi(x),
	\end{equation}
	parameterized by a feedforward neural network $\phi: \mathbb{R}^n \to \mathbb{R}^m$, such that the origin is asymptotically stable for the resulting closed-loop system
	\begin{equation} \label{eq:closed}
		\dot x = A Z(x,\phi(x)).
	\end{equation}

	\section{Robust Stability Analysis under Measurement Errors} \label{sec:controller_synthesis_noise}
	To compensate for the lack of  knowledge about  matrix $A$, our approach relies on offline experimental data collected from system \eqref{sys.d}. In practical scenarios, however, data acquisition is inevitably subject to measurement errors, which corrupt not only state-derivative measurements, but also state and control input measurements. To handle these errors, we establish a robust controller synthesis framework that explicitly accounts for the induced joint uncertainties.

	\subsection{Data Collection and Data-Consistent Model Characterization}
	To characterize the set of data-consistent models for system \eqref{sys.d}, we conduct an offline experiment to collect data. At each sampling instant $t_i$, $i = 0, \dots, T-1$, let $x(t_i)$, $u(t_i)$, and $\dot{x}(t_i)$ denote the true state, control input, and state derivative, respectively, while $x^m(t_i)$, $u^m(t_i)$, and $\dot{x}^m(t_i)$ represent their corresponding corrupted measurements. We assume that the experiment is conducted within known compact convex domains $\mathcal{X}_{\mathrm{data}} \subset \mathbb{R}^n$ and $\mathcal{U}_{\mathrm{data}} \subset \mathbb{R}^m$, such that $x(t_i), x^m(t_i) \in \mathcal{X}_{\mathrm{data}}$ and $u(t_i), u^m(t_i) \in \mathcal{U}_{\mathrm{data}}$ for all $i = 0, \dots, T-1$. These noisy measurements satisfy:
	\begin{subequations} \label{eq:measurement_noise_model}
		\begin{align}
			x^m(t_i) &= x(t_i) + e_x(t_i), \\
			u^m(t_i) &= u(t_i) + e_u(t_i), \\
			\dot{x}^m(t_i) &= \dot{x}(t_i) + e_{\dot{x}}(t_i), \label{eq:measurement_noise_model_xdot}
		\end{align}
	\end{subequations}
	where $e_x(t_i)$, $e_u(t_i)$, and $e_{\dot{x}}(t_i)$ denote unknown measurement errors. To enable robust stability analysis, we impose the following boundedness assumption on these uncertainties.
	
	\begin{assumption}\label{ass:noise_bounds}
		There exist known positive constants $\rho_x$, $\rho_u$, and $\rho_{\dot{x}}$ such that, for all $i = 0, \dots, T-1$,
		$$\Vert{}e_x(t_i)\Vert{}_2 \le \rho_x, \quad \Vert{}e_u(t_i)\Vert{}_2 \le \rho_u, \quad \Vert{}e_{\dot{x}}(t_i)\Vert{}_2 \le \rho_{\dot{x}}.$$ \hfill $\square$
	\end{assumption}
	
	To bound the propagation of measurement errors through the function library $Z(x,u)$, we utilize its Lipschitz continuity over the compact convex set $\mathcal{X}_{\mathrm{data}} \times \mathcal{U}_{\mathrm{data}}$. Specifically, by the mean value theorem,
	\begin{equation} \label{eq:lipschitz_Z}
		\|Z(x_1, u_1) - Z(x_2, u_2)\|_2 \le L_x \|x_1 - x_2\|_2 + L_u \|u_1 - u_2\|_2,
	\end{equation}
	holds for all $(x_1, u_1), (x_2, u_2) \in \mathcal{X}_{\mathrm{data}} \times \mathcal{U}_{\mathrm{data}}$, where the Lipschitz constants are given by $L_x := \sup_{(x,u) \in \mathcal{X}_{\mathrm{data}} \times \mathcal{U}_{\mathrm{data}}} \Vert{}\frac{\partial Z(x,u)}{\partial x}\Vert{}_2$ and $L_u := \sup_{(x,u) \in \mathcal{X}_{\mathrm{data}} \times \mathcal{U}_{\mathrm{data}}} \Vert{}\frac{\partial Z(x,u)}{\partial u}\Vert{}_2$.
	By Assumption~\ref{ass:noise_bounds} and \eqref{eq:lipschitz_Z}, the regressor error $e_Z(t_i) := Z(x^m(t_i), u^m(t_i)) - Z(x(t_i), u(t_i))$ is bounded by
	\begin{equation} \label{eq:regressor_bound}
		\|e_Z(t_i)\|_2 \le L_x \rho_x + L_u \rho_u.
	\end{equation}
	Defining the augmented error vector $w_i := [e_{\dot{x}}(t_i)^\top, e_Z(t_i)^\top]^\top \in \mathbb{R}^{n+s}$, it follows that
	\begin{equation} \label{eq:epsilon_bound}
		\|w_i\|_2 \le \sqrt{\rho_{\dot{x}}^2 + (L_x \rho_x + L_u \rho_u)^2} =: \rho_w,
	\end{equation}
	which guarantees $w_i w_i^\top \preceq \rho_w^2 I_{n+s}$. Substituting the relation $\dot{x}(t_i) = A Z(x(t_i), u(t_i))$ into \eqref{eq:measurement_noise_model_xdot} yields
	\begin{equation}
		\begin{split}
			\dot{x}^m(t_i) - A Z(x^m(t_i), u^m(t_i))& = {}  	e_{\dot{x}}(t_i) - A e_Z(t_i) \\
			& = \begin{bmatrix} I_n & -A \end{bmatrix} 	w_i.
		\end{split}
	\end{equation}
	To characterize the dynamics consistent with the measured data, we define the sample-wise consistency set $\mathcal{I}_i$ of system matrices as
	\begin{equation}\label{eq:consistency_set_i}
		\begin{split}
			\mathcal{I}_i = \bigg\{ \tilde{A} \in \mathbb{R}^{n \times s} \mid {} & \dot{x}^m(t_i) - \tilde{A} Z(x^m(t_i), u^m(t_i)) \\
			& = \begin{bmatrix} I_n & -\tilde{A} \end{bmatrix} 	w_i, \; w_i w_i^\top \preceq \rho_w^2 I_{n+s} \bigg\}.
		\end{split}
	\end{equation}
	By construction, the true system matrix satisfies $A \in \mathcal{I}_i$ for all $i = 0, \dots, T-1$. Setting $\Gamma := \tilde{A}^{\top} \in \mathbb{R}^{s \times n}$, we apply the matrix elimination result \cite[Proposition~1]{bisoffi2024controller} to eliminate  $w_i$ and rewrite \eqref{eq:consistency_set_i} in the equivalent Quadratic Matrix Inequality (QMI) form
	\begin{equation}
		\mathcal{I}_i = \left\{ \tilde{A} = \Gamma^{\top} \in \mathbb{R}^{n \times s} \mid \Gamma^{\top} E_i \Gamma+ F_i^{\top} \Gamma+ \Gamma^{\top} F_i + G_i \preceq 0 \right\},
	\end{equation}
	where the data matrices $E_i \in \mathbb{R}^{s \times s}$, $F_i \in \mathbb{R}^{s \times n}$, and $G_i \in \mathbb{R}^{n \times n}$ are given by
	\begin{subequations} \label{eq:sdp_matrices}
		\begin{align}
			E_i &:= Z(x^m(t_i), u^m(t_i)) Z(x^m(t_i), u^m(t_i))^{\top} - \rho_w^2 I_s, \label{eq:E_i_def} \\
			F_i &:= -Z(x^m(t_i), u^m(t_i)) (\dot{x}^m(t_i))^{\top}, \label{eq:F_i_def} \\
			G_i &:= \dot{x}^m(t_i) (\dot{x}^m(t_i))^{\top} - \rho_w^2 I_n. \label{eq:G_i_def}
		\end{align}
	\end{subequations}	
	
	To obtain a guaranteed and computationally tractable over-approximation of the intersection of all sample-wise consistency sets, $\mathcal{I} := \bigcap_{i=0}^{T-1} \mathcal{I}_i$, we construct a minimum-volume ellipsoid $\overline{\mathcal{I}} \supseteq \mathcal{I}$ via the S-procedure, based on \cite{BisoffiSCL2021tradeoffs}. Specifically, the shape matrix $\mathcal{P} = \mathcal{P}^\top \in \mathbb{R}^{s \times s}$, matrix variable $Y \in \mathbb{R}^{s \times n}$, and non-negative multipliers $\tau_i$ are obtained by solving the SDP:
	\begin{subequations} \label{eq:ellipsoid_sdp}
		\begin{align}
			& \min_{\mathcal{P}, Y, \tau_0, \dots, \tau_{T-1}}  -\log \det \mathcal{P} \label{eq:sdp_obj} \\
			& \text{s.t.} \quad  \mathcal{P} \succ 0, \quad \tau_i \ge 0, \quad i = 0, \dots, T-1, \label{eq:sdp_bounds} \\
			& \begin{bmatrix}
				-I_n - \sum_{i=0}^{T-1} \tau_i G_i & (Y - \sum_{i=0}^{T-1} \tau_i F_i)^\top & Y^\top \\
				\ast & \mathcal{P} - \sum_{i=0}^{T-1} \tau_i E_i & 0 \\
				\ast & \ast & -\mathcal{P}
			\end{bmatrix} \preceq 0. \label{eq:sdp_lmi}
		\end{align}  
	\end{subequations}
	With the ellipsoid center given by $\overline{\Gamma} := -\mathcal{P}^{-1} Y \in \mathbb{R}^{s \times n}$, the ellipsoid $\overline{\mathcal{I}}$ is parameterized as
	\begin{equation} \label{eq:ellipsoid_set}
		\overline{\mathcal{I}} = \left\{ \tilde{A} \in \mathbb{R}^{n \times s} \mid \tilde{A} = \left( \overline{\Gamma} + \mathcal{P}^{-1/2} \Upsilon \right)^{\top},  \|\Upsilon\|_2 \le 1 \right\}.
	\end{equation}
	
	\subsection{Robust Lyapunov Stability Conditions}
	Since the true system matrix satisfies $A \in \overline{\mathcal{I}}$, certifying robust Lyapunov stability across $\overline{\mathcal{I}}$ guarantees asymptotic stability for the actual closed-loop system \eqref{eq:closed}, as formalized below.
	
	\begin{theorem} \label{thm:robust_measurement}
		Consider the nonlinear system \eqref{sys.d}. Let Assumptions \ref{ass:f} and \ref{ass:noise_bounds} hold. 
		Let $\mathcal{X} \subset \mathbb{R}^n$ be a set containing the origin. 
		Suppose that there exist a scalar $\alpha >0$, neural networks $\phi: \mathbb{R}^n \to \mathbb{R}^m$ and $V: \mathbb{R}^n \to \mathbb{R}$ satisfying $\phi(0)=0$ and $V(0)=0$, such that for each $x \in \mathcal{X}\setminus \{0\}$:
		\begin{subequations}\label{eq:thm3_cond}
			\begin{align}
				&V(x)>0, \label{eq:thm3_posdef} \\
				&2 \frac{\partial V(x)}{\partial x} \overline{\Gamma}^{\top} Z(x,\phi(x)) +  \frac{1}{\alpha} \frac{\partial V(x)}{\partial x} \frac{\partial V(x)}{\partial x}^\top \nonumber \\
				&\quad + \alpha Z(x,\phi(x))^{\top} \mathcal{P}^{-1} Z(x,\phi(x)) <0. \label{eq:thm3_negdef}
			\end{align} 
		\end{subequations}
		Then, the origin is robustly asymptotically stable for all candidate closed-loop systems $\dot{x} = \tilde{A} Z(x,\phi(x))$ with $\tilde{A} \in \overline{\mathcal{I}}$, and, in particular, for the actual closed-loop system \eqref{eq:closed}.
	\end{theorem}
	
	\emph{Proof.} The proof relies on demonstrating that $V(x)$ serves as a valid Lyapunov function for all candidate closed-loop systems $\dot{x} = \tilde{A} Z(x, \phi(x))$ with $\tilde{A} \in \overline{\mathcal{I}}$. This requires verifying two properties: $(i)$ $V$ is positive definite on $\mathcal{X}$, and $(ii)$ its time derivative along the trajectories satisfies
	\begin{equation}\label{eq:lyapunov_meas}
		\frac{\partial V(x)}{\partial x} \tilde{A} Z(x,\phi (x))<0 \quad \forall x \in \mathcal{X}\setminus \{0\}, \quad \forall \tilde{A} \in \overline{\mathcal{I}}.
	\end{equation} 
	The positive definiteness of $V$ follows directly from $V(0) = 0$ together with \eqref{eq:thm3_posdef}. 
	
	Next, we show that \eqref{eq:lyapunov_meas} holds by virtue of \eqref{eq:thm3_negdef}. For each $x \in \mathcal{X}\setminus \{0\}$,  by defining
	\begin{align*}
		C(x) &:= 2 \frac{\partial V(x)}{\partial x} \overline{\Gamma}^\top Z(x, \phi(x)), \\
		E(x) &:= Z(x, \phi(x))^\top \mathcal{P}^{-1/2}, \\
		G(x) &:= \frac{\partial V(x)}{\partial x}^\top, \\
		\overline{F} &:= I_n,
	\end{align*}
	\eqref{eq:thm3_negdef} can be rewritten as  
	\begin{equation} \label{eq:petersen_cond}
		C(x) + \alpha E(x) E(x)^\top + \alpha^{-1} G(x)^\top \overline{F} G(x) < 0.
	\end{equation}
	By the strict Petersen's lemma \cite[Fact 1]{BisoffiAUT2021Petersen} applied pointwise, \eqref{eq:petersen_cond} implies that
	\begin{equation} \label{eq:petersen_equiv}
		C(x) + E(x) \Upsilon G(x) + G(x)^\top \Upsilon^\top E(x)^\top < 0
	\end{equation}
	holds for all $\Upsilon \in \mathbb{R}^{s \times n}$ satisfying $\Upsilon^\top \Upsilon \preceq \overline{F}$ (i.e., $\|\Upsilon\|_2 \le 1$). Noting that $E(x) \Upsilon G(x)$ is a scalar, we have $G(x)^\top \Upsilon^\top E(x)^\top = E(x) \Upsilon G(x)$. Substituting $C(x), E(x)$, and $G(x)$ into \eqref{eq:petersen_equiv} yields
	\begin{equation} \label{eq:lyap_robust_upsilon}
		\frac{\partial V(x)}{\partial x} \left( \overline{\Gamma} + \mathcal{P}^{-1/2} \Upsilon \right)^\top Z(x, \phi(x)) < 0, \quad \forall \|\Upsilon\|_2 \le 1.
	\end{equation}
	Recalling the parameterization of  $\overline{\mathcal{I}}$ in \eqref{eq:ellipsoid_set}, where $\tilde{A} = \left( \overline{\Gamma} + \mathcal{P}^{-1/2} \Upsilon \right)^\top$, \eqref{eq:lyap_robust_upsilon} confirms that \eqref{eq:lyapunov_meas} holds for all $x \in \mathcal{X} \setminus \{0\}$ and all $\tilde{A} \in \overline{\mathcal{I}}$. Consequently, the origin is robustly asymptotically stable for all candidate closed-loop systems with $\tilde{A} \in \overline{\mathcal{I}}$, and hence for the actual closed-loop system \eqref{eq:closed} since $A \in \overline{\mathcal{I}}$. This completes the proof. \qedp	
	
	\subsection{Discussion on Data Richness}
		Although a full row rank condition on the data matrix is not explicitly stated in the SDP \eqref{eq:ellipsoid_sdp},  in fact, this requirement is implicitly encoded in the feasibility of  \eqref{eq:ellipsoid_sdp}. 		
		To show this, assume for the sake of contradiction that  \eqref{eq:ellipsoid_sdp} is feasible, but the data matrix
		\begin{equation*}
			Z_0^m := \begin{bmatrix} Z(x^m(t_0), u^m(t_0)) & \dots & Z(x^m(t_{T-1}), u^m(t_{T-1})) \end{bmatrix}
		\end{equation*}
		does not have full row rank. The feasibility of \eqref{eq:ellipsoid_sdp} ensures the existence of a  matrix $\mathcal{P} \succ 0$ and scalars $\tau_i \ge 0$ satisfying \eqref{eq:sdp_bounds} and \eqref{eq:sdp_lmi}. From the $(2,2)$ diagonal block of \eqref{eq:sdp_lmi}, we have $\mathcal{P} - \sum_{i=0}^{T-1} \tau_i E_i \preceq 0$, which, combined with $\mathcal{P} \succ 0$, yields 
		\begin{equation} \label{eq:sum_tau_E_posdef}
			\sum_{i=0}^{T-1} \tau_i E_i \succ 0.
		\end{equation}
		This strict positive definiteness ensures that the multipliers cannot all be zero, implying $\sum_{i=0}^{T-1} \tau_i > 0$. 
		Let $\mathcal{T} := \text{diag}(\tau_0, \tau_1, \dots, \tau_{T-1})$. Substituting \eqref{eq:E_i_def} into \eqref{eq:sum_tau_E_posdef} gives	 	
		\begin{equation} \label{eq:PE_SNR_cond}
			Z_0^m \mathcal{T} (Z_0^m)^\top - \left( \sum_{i=0}^{T-1} \tau_i \rho_w^2 \right) I_s \succ 0.
		\end{equation}
		Since $Z_0^m$ does not have full row rank, there exists a non-zero vector $v \in \mathbb{R}^s$ such that $v^\top Z_0^m = 0$. Pre- and post-multiplying \eqref{eq:PE_SNR_cond} by $v^\top$ and $v$ yields 
		\begin{equation*}
			\begin{aligned}
				&v^\top \left( Z_0^m \mathcal{T} (Z_0^m)^\top - \left( \sum_{i=0}^{T-1} \tau_i \rho_w^2 \right) I_s \right) v \\
				&= -\left( \sum_{i=0}^{T-1} \tau_i \rho_w^2 \right) \|v\|_2^2 \le 0,
			\end{aligned}
		\end{equation*}
		which contradicts the strict positive definiteness required by \eqref{eq:PE_SNR_cond}. Consequently,  the feasibility of  \eqref{eq:ellipsoid_sdp} necessitates that $Z_0^m$ has full row rank, which in turn requires $T \ge s$.
		
		Moreover, \eqref{eq:PE_SNR_cond} reveals an intrinsic connection to the signal-to-noise ratio (SNR). Specifically, \eqref{eq:PE_SNR_cond} holds if and only if
		\begin{equation*}
			\lambda_{\min}\left( Z_0^m \mathcal{T} (Z_0^m)^\top \right) > \sum_{i=0}^{T-1} \tau_i \rho_w^2.
		\end{equation*}
		Here, $\lambda_{\min}\left( Z_0^m \mathcal{T} (Z_0^m)^\top \right)$ characterizes the excitation level of the measured data,  weighted by the S-procedure multipliers $\tau_i$. If this excitation level fails to dominate the noise threshold $\sum_{i=0}^{T-1} \tau_i \rho_w^2$,  the SDP \eqref{eq:ellipsoid_sdp} becomes infeasible because no positive definite matrix $\mathcal{P}$ can fulfill \eqref{eq:sdp_lmi} in this case. Therefore, condition \eqref{eq:PE_SNR_cond} serves as a generalized data richness condition that unifies the persistence of excitation (PE) and SNR requirements, and naturally recovers the rank condition $Z_0^m (Z_0^m)^\top \succ 0$ in the error-free case $\rho_w = 0$.
	
%

	\section{Neural Controller Synthesis and Formal Verification} \label{sec:synthesis_verification}
	This section extends the data-driven framework in \cite{hu2026learning} to account for measurement errors and develops an algorithmic pipeline to jointly synthesize the neural controller and neural Lyapunov function in Theorem~\ref{thm:robust_measurement}. To guarantee closed-loop stability across all data-consistent models, the synthesized candidates are formally certified via SMT verification and local Lyapunov analysis near the equilibrium.
	
	\subsection{Neural Network Parameterization and Training}
	
	\subsubsection{State Normalization}
	To mitigate numerical ill-conditioning and vanishing gradients caused by disparate physical scales during neural network training,  we introduce a linear coordinate transformation. Given the bounded domain $\mathcal{X} := \{x \in \mathbb{R}^n \mid -b_i \le x_i \le b_i, \, i=1,\dots,n\}$, the normalized state is defined as $z := Sx$, where $S := \text{diag}(1/b_1, \dots, 1/b_n)$ maps $\mathcal{X}$ onto the unit hypercube $\mathcal{X}_z := [-1, 1]^n$. This transformation yields the normalized dynamics:
	\begin{equation}
		\dot{z} = A_z \Phi(z, u),
		\label{eq:normalized_dynamics}
	\end{equation}
	where $A_z \in \mathbb{R}^{n \times s}$, and $\Phi(z, u) := T_Z Z(S^{-1}z, u)$ denotes the normalized function dictionary with a non-singular diagonal scaling matrix $T_Z \in \mathbb{R}^{s \times s}$. Accordingly, for each $i \in \{0, \dots, T-1\}$, the normalized state and state-derivative measurements are defined as $z^m(t_i) := S x^m(t_i)$ and $\dot{z}^m(t_i) := S \dot{x}^m(t_i)$,  which satisfy
	\begin{subequations} \label{eq:normalized_measurement_noise_model}
		\begin{align}
			z^m(t_i) &= z(t_i) + e_z(t_i), \label{eq:normalized_measurement_z} \\
			\dot{z}^m(t_i) &= \dot{z}(t_i) + e_{\dot{z}}(t_i), \label{eq:normalized_measurement_zdot}
		\end{align}
	\end{subequations}
	where $e_z(t_i) := S e_x(t_i) $ and $e_{\dot{z}}(t_i) := S e_{\dot{x}}(t_i)$ represent the normalized state and state-derivative measurement errors, respectively. Furthermore, the normalized regressor error satisfies
	$$e_\Phi(t_i) := \Phi(z^m(t_i), u^m(t_i)) - \Phi(z(t_i), u(t_i)) = T_Z e_Z(t_i).$$
	Let $w_{i,z} := [e_{\dot{z}}(t_i)^\top, e_\Phi(t_i)^\top]^\top = \mathcal{S} w_i$ denote the normalized augmented error vector with $\mathcal{S} := \text{diag}(S, T_Z) $. The error bound \eqref{eq:epsilon_bound} transforms into
	\begin{equation} \label{eq:normalized_noise_outer_bound}
		w_{i,z} w_{i,z}^\top = \mathcal{S} (w_i w_i^\top) \mathcal{S} \preceq \Sigma_z := \begin{bmatrix} \rho_w^2 S^2 & 0 \\ 0 & \rho_w^2 T_Z^2 \end{bmatrix}.
	\end{equation}
	Then, any data-consistent system matrix $\tilde{A}_z \in \mathbb{R}^{n \times s}$ satisfies:
	\begin{equation}
		\dot{z}^m(t_i) - \tilde{A}_z \Phi(z^m(t_i), u^m(t_i)) = \begin{bmatrix} I_n & -\tilde{A}_z \end{bmatrix} w_{i,z}.
	\end{equation}
	 By the matrix elimination lemma \cite[Proposition~1]{bisoffi2024controller}, the data-consistency condition for each sample $i \in \{0, \dots, T-1\}$ is equivalently characterized by the QMI 
	\begin{equation} \label{eq:normalized_qmi}
		\Gamma_z^\top E_{i,z} \Gamma_z + F_{i,z}^\top \Gamma_z + \Gamma_z^\top F_{i,z} + G_{i,z} \preceq 0
	\end{equation}
	in terms of $\Gamma_z := \tilde{A}_z^\top$, where:
	\begin{equation}
		\label{eq:normalized_qmi_matrices}
		\begin{aligned} 
			E_{i,z} &:= \Phi_i^m (\Phi_i^m)^\top - \rho_w^2 T_Z^2 = T_Z E_i T_Z, \\ 
			F_{i,z} &:= -\Phi_i^m (\dot{z}^m(t_i))^\top = T_Z F_i S, \\ 
			G_{i,z} &:= \dot{z}^m(t_i) (\dot{z}^m(t_i))^\top - \rho_w^2 S^2 = S G_i S, 
		\end{aligned}
	\end{equation}
	with $\Phi_i^m := \Phi(z^m(t_i), u^m(t_i))$.  Solving the SDP \eqref{eq:ellipsoid_sdp} with the transformed data matrices $(E_{i,z}, F_{i,z}, G_{i,z})$ yields $\mathcal{P}_z \succ 0$ and $Y_z$, which define the ellipsoid center $\overline{\Gamma}_z := -\mathcal{P}_z^{-1} Y_z \in \mathbb{R}^{s \times n}$. The resulting normalized ellipsoid is parameterized as
	\begin{equation} \label{eq:normalized_bounding_ellipsoid}
		\overline{\mathcal{I}}_z := \left\{ \tilde{A}_z \in \mathbb{R}^{n \times s} \mid \tilde{A}_z = (\overline{\Gamma}_z + \mathcal{P}_z^{-1/2} \Upsilon)^\top, \, \|\Upsilon\|_2 \le 1 \right\}.
	\end{equation}
	Based on \eqref{eq:normalized_bounding_ellipsoid}, the robust Lyapunov conditions \eqref{eq:thm3_cond} in normalized coordinates take the form
	\begin{subequations}\label{eq:normalized_cond}
		\begin{align}
			V_z(z) &> 0, \label{eq:normalized_cond_a} \\
			W_z(z) &< 0, \label{eq:normalized_cond_b}
		\end{align}
		\end{subequations}
	for all $z \in \mathcal{X}_z \setminus \{0\}$, where
		\begin{equation} \label{eq:W_z_def}
		\begin{aligned}
			W_z(z) &:= 2\frac{\partial V_z(z)}{\partial z}\overline{\Gamma}_z^\top \Phi(z,\psi(z)) + \frac{1}{\alpha}\frac{\partial V_z(z)}{\partial z}\left(\frac{\partial V_z(z)}{\partial z}\right)^\top \\
			&\quad + \alpha \Phi(z,\psi(z))^\top \mathcal{P}_z^{-1} \Phi(z,\psi(z)).
		\end{aligned}
		\end{equation}
	Accordingly, the synthesis objective is to find $(V_z, \psi)$ and $\alpha > 0$ satisfying \eqref{eq:normalized_cond}. Once certified, the controller in the original coordinates, recovered via $\phi(x) := \psi(Sx)$, guarantees asymptotic stability of the origin for the actual closed-loop system \eqref{eq:closed} by \cite[Proposition~1]{hu2026learning}.

	\subsubsection{Equilibrium Preservation and Network Initialization}
	To enforce the equilibrium conditions $V_z(0) = 0$ and $\psi(0) = 0$ by construction,  we adopt the zero-offset architecture
	\begin{equation}\label{eq:zero_offset}
		V_z(z) = \mathcal{N}_V(z) - \mathcal{N}_V(0), \quad \psi(z) = \mathcal{N}_u(z) - \mathcal{N}_u(0),
	\end{equation}
	where $\mathcal{N}_V \colon \mathbb{R}^n \to \mathbb{R}$ and $\mathcal{N}_u \colon \mathbb{R}^n \to \mathbb{R}^m$ are standard multilayer perceptrons (MLPs). Furthermore, to establish a well-conditioned initial topology for $V_z$ and prevent training divergence under random initializations, we pre-train $V_z(z)$ to approximate a nominal quadratic function $V_{\mathrm{target}}(z) := \beta \|z\|_2^2$ with $\beta > 0$  prior to the joint training phase.
	
	\subsubsection{Loss Function Design and Joint Optimization}
	To synthesize the neural controller $\psi$ and neural Lyapunov function $V_z$, the robust stability conditions \eqref{eq:normalized_cond} are enforced over a training dataset $\overline{\mathbb{D}} := \{z_k\}_{k=1}^N \subset \mathcal{X}_z \setminus \{0\}$. As detailed in Section~\ref{subsec:cegis_verification}, $\overline{\mathbb{D}}$ is initialized by uniform sampling and dynamically augmented with counterexamples during training. Specifically, violations of the positive definiteness condition \eqref{eq:normalized_cond_a} and the robust Lyapunov decrease condition \eqref{eq:normalized_cond_b} are penalized by:
	\begin{equation} \label{eq:loss_pd}
		L_{\text{PD}}(V_z) = \frac{1}{N} \sum_{k=1}^N \text{ReLU}\big( \epsilon \Omega(z_k) - V_z(z_k) \big)
	\end{equation}
	and
	\begin{equation} \label{eq:robust_loss_meas}
		\begin{aligned}
			L_{\text{ND}}(V_z, \psi, \alpha)  = \frac{1}{N} \sum_{k=1}^{N} \text{ReLU} \left( W_z(z_k) + \epsilon \Omega(z_k) \right),
		\end{aligned}
	\end{equation}
	respectively, where $\epsilon > 0$ is a stability margin and $\Omega(z) := z^\top z$. Furthermore, to guarantee $\alpha > 0$ without resorting to constrained optimization, we reparameterize $\alpha$ as 
	\begin{equation} \label{eq:alpha_parameterization}
		\alpha := e^{\theta_\alpha},
	\end{equation}
	where $\theta_\alpha \in \mathbb{R}$ is an unconstrained trainable scalar. 
	The candidate $(V_z, \psi)$ and $\theta_\alpha$ are then jointly updated via backpropagation by minimizing the total loss:
	\begin{equation} \label{eq:loss_total}
		L_{\mathrm{total}}(V_z, \psi, \alpha) = \gamma_1 L_{\mathrm{PD}}(V_z) + \gamma_2 L_{\mathrm{ND}}(V_z, \psi, \alpha),
	\end{equation}
	where $\gamma_1, \gamma_2 > 0$ are weighting hyperparameters.

	\subsection{Counterexample-Guided Verification and Local Stability Analysis
	}\label{subsec:cegis_verification}
	To steer network training toward critical regions prone to stability violations, an adversarial search mechanism is employed to uncover counterexamples, which are appended to the training set $\overline{\mathbb{D}}$. Formally, the counterexample set is defined as:
	\begin{equation} \label{eq:violation_set}
		\mathcal{X}_{\mathrm{ce}} := \left\{ z \in \mathcal{X}_z \setminus \{0\} \mid (V_z(z) \le 0) \lor (W_z(z) \ge 0) \right\}.
	\end{equation}	
	Both optimization-based and heuristic algorithms, such as projected gradient descent (PGD) and particle swarm optimization (PSO), can be deployed to search for counterexamples, see \cite{hu2026learning} for implementation details. This dynamic dataset augmentation scheme progressively refines $(V_z, \psi)$ toward certifiable candidates prior to formal stability certification.
					
	Because neural networks are trained on finite discrete samples, empirical training alone cannot guarantee stability across the continuous state space. We therefore employ an SMT solver to formally verify that the candidate $(V_z, \psi)$ satisfies \eqref{eq:normalized_cond}. However, standard SMT verifiers encounter numerical difficulties near the origin because $V_z(0) = 0$, which typically leads to spurious counterexamples. To circumvent this issue, we isolate a neighborhood of the origin via an exclusion ball $\mathcal{B}_\sigma(0) := \{z \in \mathbb{R}^n \mid \Vert{}z\Vert{}_2 < \sigma\}$ of radius $\sigma > 0$, thereby restricting SMT verification to the outer domain $\mathcal{X}_{\mathrm{SMT}} := \mathcal{X}_z \setminus \mathcal{B}_\sigma(0)$. Stability within $\mathcal{B}_\sigma(0)$ is subsequently certified via local Lyapunov analysis developed below, which, together with the outer SMT verification, guarantees asymptotic stability of the origin.
	
	For any candidate model $\tilde{A}_z \in \overline{\mathcal{I}}_z$, the normalized closed-loop dynamics are governed by
	\begin{equation} \label{eq:closed_loop_dynamics_measurement}
		\dot{z} = f_{\mathrm{cl}, \tilde{A}_z}(z) := \left(\overline{\Gamma}_z + \mathcal{P}_z^{-1/2} \Upsilon\right)^\top \Phi(z, \psi(z)).
	\end{equation}
	Let $J_\Phi(0) := \left. \frac{\partial \Phi(z,\psi(z))}{\partial z} \right|_{z=0} \in \mathbb{R}^{s \times n}$. The first-order Taylor expansion of \eqref{eq:closed_loop_dynamics_measurement} around $z = 0$ is given by
	\begin{equation} \label{eq:robust_closed_loop_taylor_measurement}
		\dot{z} = A_{\mathrm{cl}, \Upsilon} z + g_\Upsilon(z),
	\end{equation}
	where $A_{\mathrm{cl}, \Upsilon} := A_0 + \Upsilon^\top \mathcal{P}_z^{-1/2} J_\Phi(0)$  with $A_0 := \overline{\Gamma}_z^\top J_\Phi(0)$, and $g_\Upsilon(z)$ denotes the higher-order remainder satisfying $g_\Upsilon(0) = 0$ and $\left. \frac{\partial g_\Upsilon(z)}{\partial z} \right|_{z=0} = 0$.  Consider a candidate local quadratic Lyapunov function $V_{\mathrm{loc}}(z) := z^\top \Pi z$ with $\Pi \in \mathbb{S}^n_{>0}$. Its time derivative along the trajectories of \eqref{eq:robust_closed_loop_taylor_measurement} evaluates to
	\begin{equation} \label{eq:robust_v_dot_expansion_measurement}
		\dot{V}_{\mathrm{loc}}(z) = z^\top \left( A_{\mathrm{cl}, \Upsilon}^\top \Pi + \Pi A_{\mathrm{cl}, \Upsilon} \right) z + 2 z^\top \Pi g_\Upsilon(z).
	\end{equation}
	Since $\Vert{}\Upsilon\Vert{}_2 \le 1$, applying Petersen's lemma ensures that, for any scalar $\varphi > 0$, the quadratic term in \eqref{eq:robust_v_dot_expansion_measurement} satisfies
	\begin{equation} \label{eq:robust_quadratic_bound_measurement}
		\begin{aligned}
			& z^\top \left( A_{\mathrm{cl}, \Upsilon}^\top \Pi + \Pi A_{\mathrm{cl}, \Upsilon} \right) z \\
			&= z^\top \Big( A_0^\top \Pi + \Pi A_0 + J_{\Phi}(0)^\top \mathcal{P}_z^{-1/2} \Upsilon \Pi \\
			&\qquad \quad + \Pi \Upsilon^\top \mathcal{P}_z^{-1/2} J_{\Phi}(0) \Big) z \\
			&\le z^\top \left( A_0^\top \Pi + \Pi A_0 + \frac{1}{\varphi} \Pi^2 + \varphi J_{\Phi}(0)^\top \mathcal{P}_z^{-1} J_{\Phi}(0) \right) z.
		\end{aligned}
	\end{equation}
	For a given scalar $\mu \in (0, 1)$, we solve the following SDP over $\Pi \in \mathbb{S}^n_{>0}$, $\varphi > 0$, and $\gamma \in \mathbb{R}$:
	\begin{equation} \label{eq:robust_lmi_sdp_opt_measurement}
		\begin{aligned}
			\max_{\Pi \in \mathbb{S}^n_{>0}, \, \varphi, \, \gamma} \quad & \gamma \\
			\text{s.t.} \quad & \mu I_n \preceq \Pi \preceq I_n, \quad \varphi > 0, \\
			& \begin{bmatrix} M_{11} & \Pi \\ \ast & -\varphi I_n \end{bmatrix} \preceq 0,
		\end{aligned}
	\end{equation}
	where $M_{11} := A_0^\top \Pi + \Pi A_0 + \varphi J_{\Phi}(0)^\top \mathcal{P}_z^{-1} J_{\Phi}(0) + \gamma I_n$. By the Schur complement, any feasible solution to \eqref{eq:robust_lmi_sdp_opt_measurement} with $\gamma > 0$ guarantees that $z^\top \left( A_{\mathrm{cl}, \Upsilon}^\top \Pi + \Pi A_{\mathrm{cl}, \Upsilon} \right) z \le -\gamma \|z\|_2^2$ holds for all $\tilde{A}_z \in \overline{\mathcal{I}}_z$. If the SDP  \eqref{eq:robust_lmi_sdp_opt_measurement} fails to yield $\gamma > 0$, the candidate $(V_z, \psi)$ is rejected, prompting the training loop to re-synthesize $(V_z, \psi)$.
	
	\begin{algorithm}[t]
		\caption{\normalsize Synthesis and SMT-Based Verification of Robust Neural Controllers}
		\label{alg:synthesis}
		\begin{algorithmic}[1]
			\renewcommand{\algorithmicrequire}{\textbf{Input:}}
			\renewcommand{\algorithmicensure}{\textbf{Output:}}
			\REQUIRE Identified model set \eqref{eq:normalized_bounding_ellipsoid}, state domain $\mathcal{X}_z$, exclusion radius $\sigma$, and hyperparameters $\epsilon, \beta, \gamma_1, \gamma_2$, $\gamma_u$.
			\ENSURE Certified neural controller $\psi(z)$ and Lyapunov function $V_z(z)$.
			
			\STATE \textbf{Initialization:} Initialize $\psi(z)$ and $V_z(z)$ with $\psi(0)=0, V_z(0)=0$; pre-train $V_z$ towards $V_{\mathrm{target}}$; sample initial dataset $\overline{\mathbb{D}} \subset \mathcal{X}_z \setminus \{0\}$.
			
			\WHILE{\textbf{true}}
			\REPEAT
			\STATE Update $(V_z, \psi, \alpha)$ by minimizing $L_{\mathrm{total}}$ over  $\overline{\mathbb{D}}$ with $\alpha = e^{\theta_\alpha}$.
			\STATE Search for counterexamples $\mathbb{D}_{\mathrm{ce}}$.		
			\STATE Augment dataset: $\overline{\mathbb{D}} \leftarrow \overline{\mathbb{D}} \cup \mathbb{D}_{\mathrm{ce}}$.
			\UNTIL{$\mathbb{D}_{\mathrm{ce}} = \emptyset$}
			
			\STATE Invoke SMT solver to verify  \eqref{eq:normalized_cond} on $\mathcal{X}_{\mathrm{SMT}}$.
			\IF{SMT solver returns counterexamples $\mathbb{D}_{\mathrm{SMT}}$}
			\STATE Augment dataset: $\overline{\mathbb{D}} \leftarrow \overline{\mathbb{D}} \cup \mathbb{D}_{\mathrm{SMT}}$.
			\ELSE
			\STATE Solve SDP \eqref{eq:robust_lmi_sdp_opt_measurement} via a line search over $\mu \in (0, 1)$ to  maximize $\sigma_{\mathrm{threshold}}$.
			\IF{\eqref{eq:robust_lmi_sdp_opt_measurement} yields $\gamma > 0$ \textbf{and} $\sigma < \sigma_{\mathrm{threshold}}$}
			\RETURN $\psi, V_z$.	
			\ELSE
			 
			\STATE Sample $\mathbb{D}_{\mathrm{loc}}$ and update $(V_z, \psi, \alpha)$ by minimizing $L_{\mathrm{loc}}$ over $\mathbb{D}_{\mathrm{loc}}$.
			\STATE  Augment dataset: $\overline{\mathbb{D}} \leftarrow \overline{\mathbb{D}} \cup \mathbb{D}_{\mathrm{loc}}$.
			\ENDIF
			\ENDIF
			\ENDWHILE
		\end{algorithmic}
	\end{algorithm}
	
	When the SDP \eqref{eq:robust_lmi_sdp_opt_measurement} yields a solution with $\gamma > 0$, we certify local stability via the sublevel set of $V_{\mathrm{loc}}$ that encloses $\mathcal{B}_\sigma(0)$:
	\begin{equation} \label{eq:R_loc_def}
		\mathcal{R}_{\mathrm{loc}} := \left\{ z \in \mathbb{R}^n \mid z^\top \Pi z \le \lambda_{\max}(\Pi)\sigma^2 \right\}.
	\end{equation}
	Since $\max_{\|z\|_2 \le \sigma} z^\top \Pi z = \lambda_{\max}(\Pi)\sigma^2$, the inclusion $\mathcal{B}_\sigma(0) \subseteq \mathcal{R}_{\mathrm{loc}}$ holds.
	Because $\mathcal{R}_{\mathrm{loc}}$ is convex and contains the origin, Taylor's theorem together with the Cauchy--Schwarz inequality yield the following bound on the higher-order cross-term for all $z \in \mathcal{R}_{\mathrm{loc}}$:
	\begin{equation} \label{eq:robust_higher_order_cross_term_bound_measurement}
		\begin{aligned}
			2 z^\top \Pi  g_\Upsilon(z) &\le 2 \sum_{i=1}^n \|\Pi_{i,\cdot}\|_2 \|z\|_2 \left( \frac{1}{2} H_{i, \overline{\mathcal{I}}_z} \|z\|_2^2 \right) \\
			&= \sum_{i=1}^n \|\Pi_{i,\cdot}\|_2 H_{i, \overline{\mathcal{I}}_z} \|z\|_2^3,
		\end{aligned}
	\end{equation}
	where $\Pi_{i,\cdot}$ denotes the $i$-th row of $\Pi$, and $H_{i, \overline{\mathcal{I}}_z} := \max_{\tilde{A}_z \in \overline{\mathcal{I}}_z} \max_{z \in \mathcal{R}_{\mathrm{loc}}} \|\nabla^2 f_{\mathrm{cl}, \tilde{A}_z, i}(z)\|_2$ represents a uniform upper bound on the Hessian spectral norm of the $i$-th component of $f_{\mathrm{cl}, \tilde{A}_z}$ over $\mathcal{R}_{\mathrm{loc}}$. With $f_{\mathrm{cl}, 0}(z) := \overline{\Gamma}_z^\top \Phi(z,\psi(z))$, it follows from \eqref{eq:closed_loop_dynamics_measurement} that 
	\begin{equation} \label{eq:hessian_conservative_bound_measurement}
		\begin{aligned}
			H_{i, \overline{\mathcal{I}}_z} & \le  \overline{H}_{i, \overline{\mathcal{I}}_z} := \max_{z \in \mathcal{R}_{\mathrm{loc}}} \|\nabla^2 f_{\mathrm{cl}, 0, i}(z)\|_2 \\
			&  + \Vert{}\mathcal{P}_z^{-1/2}\Vert{}_2 \left( \sum_{j=1}^s \max_{z \in \mathcal{R}_{\mathrm{loc}}} \Vert{}\nabla^2 \Phi_j(z, \psi(z))\Vert{}_2^2 \right)^{\frac{1}{2}}.
		\end{aligned}
	\end{equation}
	Note that this analysis requires $Z(x, u)$ (and thus $\Phi(z, u)$) as well as the activation functions of $\psi(z)$ to be twice continuously differentiable. In implementation, $\overline{H}_{i, \overline{\mathcal{I}}_z}$ is evaluated numerically via automatic differentiation by taking the maximum spectral norm across a dense grid of samples in $\mathcal{R}_{\mathrm{loc}}$. 		
	Defining $K_{g, \overline{\mathcal{I}}_z} := \sum_{i=1}^n \|\Pi_{i,\cdot}\|_2 \overline{H}_{i, \overline{\mathcal{I}}_z}$, and substituting \eqref{eq:robust_quadratic_bound_measurement} and \eqref{eq:robust_higher_order_cross_term_bound_measurement} into \eqref{eq:robust_v_dot_expansion_measurement} yields
	\begin{equation} \label{eq:robust_v_dot_final_bound_measurement}
		\dot{V}_{\mathrm{loc}}(z) \le -\left( \gamma - K_{g, \overline{\mathcal{I}}_z} \|z\|_2 \right) \|z\|_2^2, \quad \forall \tilde{A}_z \in \overline{\mathcal{I}}_z, \, \forall z \in \mathcal{R}_{\mathrm{loc}}.
	\end{equation}
	Setting $\sigma_{\mathrm{loc}} := \frac{\gamma}{K_{g, \overline{\mathcal{I}}_z}}$, the inclusion $\mathcal{R}_{\mathrm{loc}} \subset \mathcal{B}_{\sigma_{\mathrm{loc}}}(0)$ ensures that $\dot{V}_{\mathrm{loc}}(z) < 0$ holds on $\mathcal{R}_{\mathrm{loc}} \setminus \{0\}$, thereby rendering $\mathcal{R}_{\mathrm{loc}}$ positively invariant. Since $\max_{z \in \mathcal{R}_{\mathrm{loc}}} \|z\|_2 = \sigma \sqrt{\frac{\lambda_{\max}(\Pi)}{\lambda_{\min}(\Pi)}}$, this inclusion holds if and only if
	\begin{equation} \label{eq:robust_sigma_threshold_criterion_measurement}
		\sigma < \sigma_{\mathrm{threshold}} := \sigma_{\mathrm{loc}} \sqrt{\frac{\lambda_{\min}(\Pi)}{\lambda_{\max}(\Pi)}}.
	\end{equation}		
		
	To combine the outer SMT verification with the local analysis, consider a sublevel set $\mathcal{R}_c := \{z \in \mathbb{R}^n \mid V_z(z) \le c\}$ with $c > 0$ chosen such that $\mathcal{B}_\sigma(0) \subset \mathcal{R}_c \subset \mathcal{X}_z$. SMT verification of \eqref{eq:normalized_cond_b} certifies that $W_z(z) < 0$ on $\mathcal{R}_c \setminus \mathcal{B}_\sigma(0)$, driving all trajectories initialized in $\mathcal{R}_c$ to enter $\mathcal{B}_\sigma(0)$ in finite time. Under \eqref{eq:robust_sigma_threshold_criterion_measurement}, every entering trajectory remains within $\mathcal{R}_{\mathrm{loc}}$ and converges to the origin. Consequently, the origin is robustly asymptotically stable for all $\tilde{A}_z \in \overline{\mathcal{I}}_z$.
	
	If \eqref{eq:robust_sigma_threshold_criterion_measurement} is violated, the candidate $(V_z, \psi)$ is rejected. We then draw a sample set $\mathbb{D}_{\mathrm{loc}} := \{z_k\}_{k=1}^{N_{\mathrm{loc}}}$ near the origin and perform a local refinement stage over $\mathbb{D}_{\mathrm{loc}}$ to minimize
	\begin{equation}\label{eq:local_finetune_loss}
		L_{\mathrm{loc}}(V_z, \psi, \alpha) := L_{\mathrm{total}}(V_z, \psi, \alpha) + \gamma_u \frac{1}{N_{\mathrm{loc}}} \sum_{k=1}^{N_{\mathrm{loc}}} \|\psi(z_k)\|_2^2,
	\end{equation}
	where $L_{\mathrm{total}}$ is evaluated on $\mathbb{D}_{\mathrm{loc}}$ and $\gamma_u > 0$ is a regularization weight. Subsequently, $\mathbb{D}_{\mathrm{loc}}$ is appended to $\overline{\mathbb{D}}$, and the algorithm returns to the joint training phase to re-synthesize $(V_z, \psi)$.
	The overall algorithmic pipeline of the proposed counterexample-guided synthesis and verification framework is summarized in Algorithm~1.
	
	\begin{rem} \label{rem:line_search_mu}
		Note that increasing $\mu$ tends to contract $\mathcal{R}_{\mathrm{loc}}$ toward $\mathcal{B}_\sigma(0)$, which tightens the Hessian bound $\overline{H}_{i, \overline{\mathcal{I}}_z}$ and increases the ratio $\sqrt{\frac{\lambda_{\min}(\Pi)}{\lambda_{\max}(\Pi)}}$. However, this comes at the expense of narrowing the feasible set of \eqref{eq:robust_lmi_sdp_opt_measurement} and thus reducing $\gamma$. To balance this trade-off and facilitate the satisfaction of \eqref{eq:robust_sigma_threshold_criterion_measurement}, a line search is conducted over $\mu \in (0, 1)$ to maximize $\sigma_{\mathrm{threshold}}$. If \eqref{eq:robust_sigma_threshold_criterion_measurement} remains violated after this search, the local refinement stage further enlarges $\sigma_{\mathrm{threshold}}$ from the synthesis side. Specifically, targeted updates near the origin improve the local decay rate $\gamma$ of the linearized dynamics $\dot{z} = A_{\mathrm{cl}, \Upsilon} z$, whereas the quadratic penalty on $\psi(z)$ restricts local control gains and nonlinear variations, thereby reducing $\overline{H}_{i, \overline{\mathcal{I}}_z}$. \hfill $\blacksquare$
	\end{rem}

	\section{Numerical Results}
	\label{sec:numerical_results}
		Consider the dynamics of an inverted pendulum:
		\begin{equation} \label{eq:inverted_pendulum}
			\begin{aligned}
				\dot{x}_1 &= x_2, \\
				\dot{x}_2 &= -\frac{d}{m \ell^2} x_2 + \frac{g}{\ell} \sin x_1 + \frac{1}{m \ell^2} u,
			\end{aligned}
		\end{equation}
		where $x_1$ and $x_2$ denote the angular position and angular velocity, respectively, and $u$ is the applied control torque. The dynamics can be expressed via the function dictionary $Z(x, u) = [x_1, x_2, \sin x_1, u]^\top$. The origin represents the unstable upright equilibrium, and the control objective is to robustly stabilize the system at the origin in the presence of measurement errors.
			
		Let $\mathcal{X} = \{x \in \mathbb{R}^2 \mid -b_i \le x_i \le b_i, \; i = 1, 2\}$ denote the domain of interest with physical bounds $b_1 = 3.14$ and $b_2 = 2.0$. For offline data collection, $T = 400$ samples are generated from \eqref{eq:inverted_pendulum} with system parameters $m = 0.1$, $\ell = 2.0$, $g = 9.81$, and $d = 0.01$, by uniformly sampling $u \in [-2, 2]$ and $x \in \mathcal{X}$. The state, input, and state-derivative measurements are corrupted by measurement errors with known bounds $\rho_x = \rho_u = \rho_{\dot{x}} = 0.01$. Based on the Lipschitz constants $L_x = \sup_{x} \Vert{}\frac{\partial Z}{\partial x}\Vert{}_2 = \sqrt{2}$ and $L_u = \Vert{}\frac{\partial Z}{\partial u}\Vert{}_2 = 1$, we obtain $\rho_w = \sqrt{\rho_{\dot{x}}^2 + (L_x \rho_x + L_u \rho_u)^2} \approx 0.0262$. 				
		Let $S = \operatorname{diag}(\frac{1}{b_1}, \frac{1}{b_2})$ and $T_Z = \operatorname{diag}(\frac{1}{b_1}, \frac{1}{b_2}, 1, 1)$. In the normalized coordinates $z = Sx$, the transformed dynamics take the form
		\begin{equation} \label{eq:normalized_pendulum_dynamics}
			\begin{aligned}
				\dot{z}_1 &= \frac{b_2}{b_1} z_2, \\
				\dot{z}_2 &= -\frac{d}{m \ell^2} z_2 + \frac{g}{\ell b_2} \sin(b_1 z_1) + \frac{1}{m \ell^2 b_2} u,
			\end{aligned}
		\end{equation}
		with the normalized function dictionary $\Phi(z, u) = T_Z Z(S^{-1}z, u) = [z_1, z_2, \sin(b_1 z_1), u]^\top$.
		Solving the SDP \eqref{eq:ellipsoid_sdp} with the transformed data matrices \eqref{eq:normalized_qmi_matrices} then yields the ellipsoid parameters $\mathcal{P}_z$ and $\overline{\Gamma}_z$.
		
		Both $V_z(z)$ and $\psi(z)$ are parameterized as feedforward neural networks with a single hidden layer of $100$ neurons and $\tanh$ activations. To enforce the equilibrium conditions $V_z(0) = 0$ and $\psi(0) = 0$, the zero-offset architecture \eqref{eq:zero_offset} is employed. The scalar $\alpha$ is parameterized via \eqref{eq:alpha_parameterization}, with  $\theta_\alpha$ co-optimized alongside the network weights. Prior to joint synthesis, $V_z(z)$ is pre-trained to approximate $V_{\mathrm{target}}(z) = \Vert{}z\Vert{}_2^2$. In the loss function, we set the stability margin to $\epsilon = 0.01$ and the penalty weights to $\gamma_1 = \gamma_2 = 20.0$.  All trainable parameters are updated using the Adam optimizer with a learning rate of $1 \times 10^{-3}$.
		
		For sampling and verification, we set the exclusion ball radius to $\sigma = 0.03$ and define the outer SMT verification domain as $\mathcal{X}_{\mathrm{SMT}} := \{z \in \mathcal{X}_z \mid \Vert{}z\Vert{}_2 \ge \sigma\}$, where $\mathcal{X}_z = [-1, 1]^2$. The training dataset $\overline{\mathbb{D}}$ is initialized with $50$ batches of $300$ samples drawn uniformly over $\mathcal{X}_z$. Within each inner training loop, counterexamples are searched via the PGD algorithm over $p = 60$ iterations with step size $\kappa = 0.04$. Each search is initialized with $60$ batches of $300$ candidate states drawn via a hybrid strategy: $70\%$ are sampled uniformly over $\mathcal{X}_z$, and $30\%$ are sampled within the annular region $0.5\sigma \le \Vert{}z\Vert{}_2 \le 3\sigma$ around  $\partial\mathcal{B}_{\sigma}(0)$.  Formal verification of \eqref{eq:normalized_cond} on $\mathcal{X}_{\mathrm{SMT}}$ is performed using the SMT solver dReal \cite{gao2013dreal, gao2012delta}, with a precision tolerance of $\delta = 5 \times 10^{-5}$. In the local refinement stage,  $\mathbb{D}_{\mathrm{loc}}$ consists of $N_{\mathrm{loc}} = 4000$ samples drawn uniformly from $\{z \in \mathbb{R}^2 \mid 0 < \|z\|_2 \le 2.5\sigma\}$, over which the trainable parameters are updated using Adam with a learning rate of $3 \times 10^{-4}$ and a regularization weight of $\gamma_u = 10^{-3}$. 
	
		Upon termination of Algorithm 1, the co-optimized scalar converges to $\alpha^* = e^{\theta_\alpha^*} = 3.1616$, and dReal formally verifies \eqref{eq:normalized_cond} over $\mathcal{X}_{\mathrm{SMT}}$.  For the inner exclusion ball $\mathcal{B}_\sigma(0)$, the line search over $\mu \in (0, 1)$ achieves the certified threshold $\sigma_{\mathrm{threshold}} = 0.0347$ at $\mu = 0.08$. Since $\sigma < \sigma_{\mathrm{threshold}}$, the recovered controller $u = \psi(Sx)$ certifies robust asymptotic stability under the considered measurement errors.
		
\begin{figure}[ht!]
			\centering
			\includegraphics[width=0.75\columnwidth]{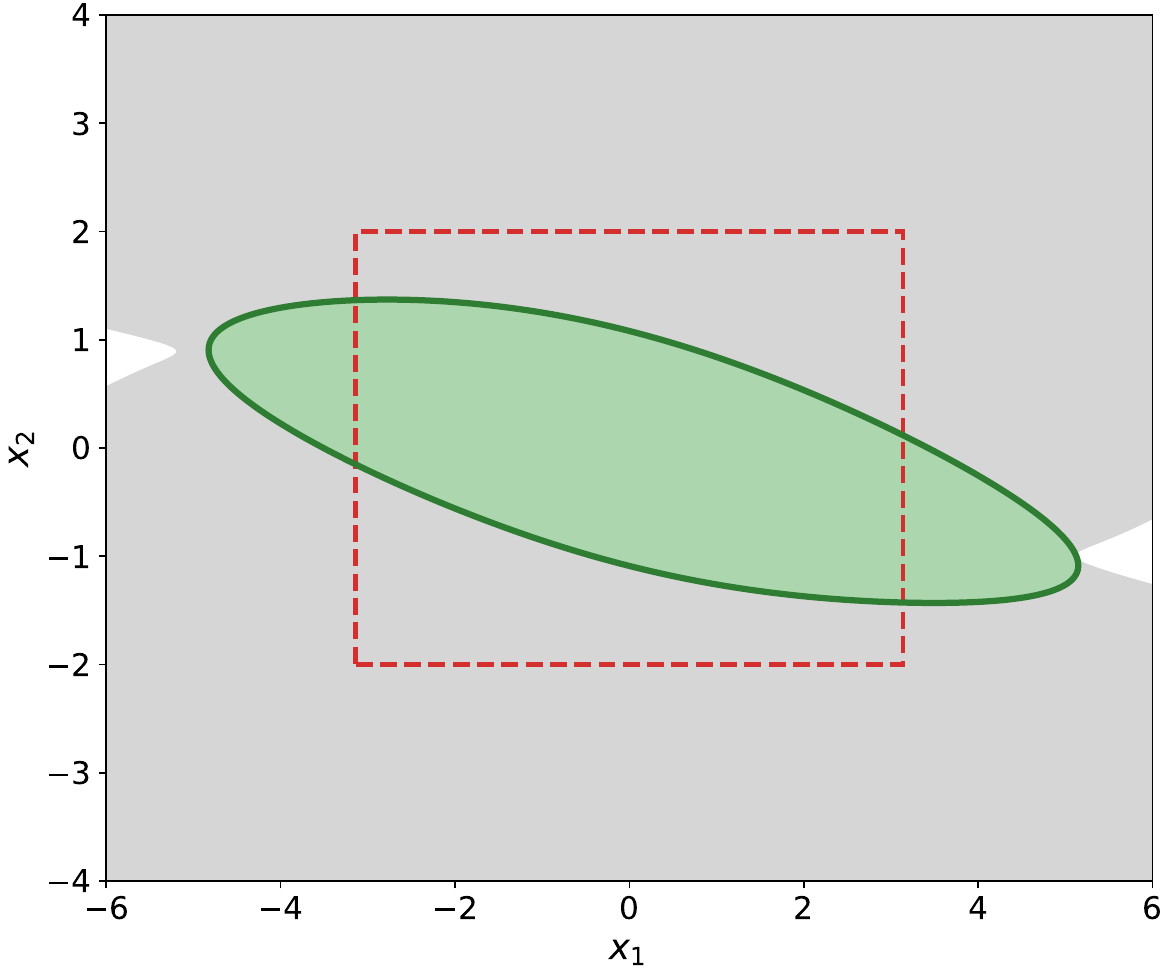}
				\caption{The grey set represents the set $\mathcal{H}_W$, the green set is the sub-level set $\mathcal{R}_{x,c}$ contained in $\mathcal{H}_W \cup \{0\}$ with $c = 0.4049$, and the red dashed box delineates the verified domain $\mathcal{X}$.}
			\label{fig:pendulum_roa_noise}
		\end{figure}

		To evaluate closed-loop performance, we numerically determine the set $\mathcal{H}_W := \{x \in \mathbb{R}^2 \mid W_z(Sx) < 0\}$, over which  $V_z(Sx)$ decreases along all candidate closed-loop trajectories. Accordingly, any sub-level set $\mathcal{R}_{x,c} = \{x \in \mathbb{R}^2 \mid V_z(Sx) \le c\}$ with $c > 0$ contained within $\mathcal{H}_W \cup \{0\}$ provides an estimate of the region of attraction (ROA). Figure~\ref{fig:pendulum_roa_noise} illustrates $\mathcal{H}_W$, a sub-level set $\mathcal{R}_{x,c}$, and the domain $\mathcal{X}$. Notably, $\mathcal{R}_c$ is larger than any sub-level set of $V_z(Sx)$ contained in $\mathcal{X}$, which indicates that the synthesized neural controller performs better than theoretically predicted.
		
	\section{Conclusion} \label{sec:conclusion}
	In this paper, we have developed a robust neural control framework for unknown nonlinear systems subject to measurement errors in the state, input, and state derivative. Based on an ellipsoidal over-approximation of the set of data-consistent models, a neural feedback controller and a neural Lyapunov function are jointly synthesized via a counterexample-guided optimization scheme. To avoid numerical issues near the equilibrium, SMT-based verification over the outer domain is complemented by a local Lyapunov analysis, which together certifies robust asymptotic stability of the origin. Future research will explore scalability to higher-dimensional systems and extensions to safety-critical control.
	
\bibliographystyle{IEEEtran}
\bibliography{refs-4}


\end{document}